\documentclass[pra,twocolumn,floatfix]{revtex4-2}
\usepackage{amsmath,amssymb,bm,graphicx}
\usepackage[colorlinks=true,linkcolor=blue,citecolor=blue,urlcolor=blue]{hyperref}

\begin{document}

\title{The Aharonov--Bohm phase of an exactly solvable quantum solenoid, ring by ring}

\author{M. S. Shikakhwa}
\email{shikakhwa@gmail.com}
\affiliation{Department of Basic Sciences, TED University, Ziya G\"okalp Caddesi No:48, 06420 Ankara, T\"urkiye}

\date{\today}

\begin{abstract}
We study the Aharonov--Bohm (AB) effect with its solenoid (the source) treated as a quantum system: a long stack of coaxial rings, each carrying a charged carrier, on a neutralizing background, coupled at Darwin order to a passing charged particle (the probe). Each carrier couples to the probe only through the flux of the probe's magnetic field through its ring, and the source Hamiltonian depends only on the carriers' angular momenta, so the evolution is exact for any initial state of the source. Its first-order effect is a rotation: the probe rotates every carrier about the axis, by an angle that does not depend on the carrier's state. The phase contributed by a single ring is independent of the probe's speed but depends on the shape of its path: for a closed probe loop it is the flux of that ring's own field through the loop, which is gauge invariant and geometric. The sum over rings is the topological AB phase, $q_p\Phi/\hbar$ times the winding number, because the rings' fields cancel outside the solenoid. Each ring alone also exerts a force on the probe, whose velocity components then fail to commute, a sign that its velocity changes; the same cancellation of the fields removes these forces, so that the probe's velocity is conserved, as quantum mechanics requires. By reciprocity, the phase contributed by each ring equals, instant by instant along the path, the phase the probe acquires from that ring's vector potential, so that the sum over rings is the phase of the standard coupling of the probe to the solenoid's vector potential. With the probe's kinetic term added, the probe--source interaction is a single term of the Lagrangian; quantizing the source with the probe's path prescribed, or the probe with the source's currents prescribed, gives two readings of this term, so that the interaction is counted once. The phase of each ring is the product of its carrier's mean canonical angular momentum and the rotation the probe imparts to it, so both are needed for the phase: the rotation is the source's response to the probe, and the mean angular momentum turns it into a phase. The spread of the angular momentum about its mean turns the rotation instead into a record of the probe's path, which reduces the visibility. A source with zero flux isolates the role of the mean: the rotation, the induced currents, the diamagnetic phase and, for localized carriers, the loss of visibility all persist, while only the AB phase vanishes. The model places several recent local accounts of the AB effect within one exactly solvable system.
\end{abstract}

\maketitle

%======================================================================
\section{Introduction}
\label{sec:intro}

In the magnetic Aharonov--Bohm (AB) effect~\cite{EhrenbergSiday1949,AharonovBohm1959} a charged particle that travels only through regions free of electromagnetic fields acquires a phase that is topological: it depends only on the magnetic flux $\Phi$ enclosed by its paths and on how they wind around it, not on their shape or on the particle's speed. For two paths that pass on opposite sides of the flux, the phase difference is $q\Phi/\hbar$. The effect is confirmed experimentally~\cite{Chambers1960,Tonomura1986}, and it is usually described by coupling the particle to the vector potential of a fixed, classical source. In that description the source is idealized twice: it is rigid, so that its currents do not respond to the particle, and the particle is a test charge, whose own field is ignored~\cite{Peshkin1981}.

A line of work has asked what changes when the source is itself treated quantum mechanically, so that the phase can be traced to a local interaction between the particle's field and the source. Early on, Peshkin, Talmi and Tassie modeled the solenoid as a rigid charged rotor~\cite{PTT1961}, and Santos and Gonzalo quantized the field and derived the phase from the exchange of virtual photons between the particle and a magnet made of atomic dipoles in sharp angular-momentum states, as the time integral of the interaction energy of their magnetic fields~\cite{SantosGonzalo1999}. Rubaev and Fedichkin built the phase from the Zeeman phases of the solenoid's spin magnetic dipoles in the particle's field~\cite{RubaevFedichkin2021}. Vaidman explained the phase through the displacement of the source's charges by the particle's field~\cite{Vaidman2012}; Aharonov, Cohen and Rohrlich (ACR) replied that the phase arises without any corresponding local effect~\cite{ACR2015Comment} (see Vaidman's reply~\cite{Vaidman2015Reply}), and argued in a longer analysis that it requires a source with sharp angular momentum~\cite{ACR2016}. Pearle and Rizzi quantized a two-shell source made of rings of localized charges, showed that the joint system acquires the AB phase once, not twice~\cite{PearleRizzi2017a}, and that the phase can be attributed equally to the electron, to the solenoid, or to the quantized field~\cite{PearleRizzi2017b}. Marletto and Vedral quantized the field and argued that the phase is generated locally~\cite{MarlettoVedral2020}, which Saldanha extended to a manifestly gauge-independent treatment in the Lorenz gauge~\cite{Saldanha2021}. Li, Hansson and Ku obtained a gauge-independent description from the overlap of the particle's and the source's magnetic fields, decomposing the field into tubes along its field lines, at the price of a nonlocal description~\cite{LiHanssonKu2022}. More recently, Hayashi~\cite{Hayashi2023}, Saldanha~\cite{Saldanha2024} and Wakamatsu~\cite{Wakamatsu2024} showed that in these approaches the phase accumulated along a non-closed path is gauge dependent and not observable, and Gao proposed to split the phase into equal source and probe halves~\cite{Gao2026Half}; see also the exchange in Refs.~\cite{Gao2025Comment,MarlettoVedral2025Reply} and Ref.~\cite{Gao2026PLA}. A classical counterpart of these questions goes back to Trammel, who noted that a passing charge sets the solenoid rotating~\cite{Trammel1964}, and to Boyer's analysis of classical lag effects~\cite{Boyer1973a,Boyer1973b,Boyer2023}.

Four questions run through this literature. (i) How do local, two-body interactions between the particle and the elements of the source add up to a phase that depends only on the topology of the particle's paths? (ii) If the phase arises from local interactions with the source, why does the particle's velocity stay constant, as quantum mechanics requires? ACR raised this question against local accounts of the effect~\cite{ACR2015Comment,ACR2016}. (iii) Is the interaction between the particle and the source counted once, or does a quantum source add a second contribution to the one carried by the potential? (iv) Is the phase produced by the source's sharp angular momentum, as ACR argue, or by the displacement the particle induces in it, as Vaidman argues?

In this paper we answer these questions within a model that is close to a real solenoid and that can be solved exactly. The source is a long stack of coaxial rings, each carrying one charged carrier, on a static neutralizing background; the charged particle, which we call the probe, is a point charge passing the solenoid. We keep all magnetic interactions at Darwin order, including the mutual inductance of the rings. The model allows each of these questions to be answered exactly.

The paper is organized as follows. Section~\ref{sec:model} introduces the model: the source and the probe, the Lagrangian and the approximations on which it rests, and the resulting source Hamiltonian and its evolution. Section~\ref{sec:rings} follows the probe's phase ring by ring. It computes the contribution of a single ring, examines how the contributions combine in the sum over the stack, for carriers in angular-momentum eigenstates and in superpositions of them, and discusses the conditions under which the result holds and how it compares with a decomposition of the source into flux tubes. Section~\ref{sec:recip} adds the probe's kinetic term and shows that the probe--source interaction is a single term of the Lagrangian, whose two readings are the source-side phase and the standard coupling of the probe to the solenoid's vector potential; that the cancellation that makes the phase topological also keeps the probe's velocity constant; and that the interaction is counted once. Section~\ref{sec:product} analyzes the phase in terms of the carriers' angular momenta and the rotation the probe induces in them, examines sources that interact with the probe in the same way but carry no net flux, and discusses phases accumulated along open paths. Section~\ref{sec:conclusions} summarizes the results and discusses the limitations of the model. The derivations were checked, and some of them extended, with the help of an AI assistant, as described in the AI Use Disclosure; all were verified by the author.

%======================================================================
\section{Model}
\label{sec:model}

This section sets up the model and quantizes the source. The probe's motion is prescribed throughout; its own dynamics enters only in Sec.~\ref{sec:recip}. Here and below, ``first order'' and ``second order'' refer to powers of the probe's charge $q_p$, that is, of the probe--source coupling: the phase linear in $q_p$, which Sec.~\ref{sec:sum} shows to be the AB phase, is of first order, the source's diamagnetic and polarization responses of second order. The counting classifies terms by how they depend on $q_p$, not by their size; Sec.~\ref{sec:zeroflux} estimates the second-order phase.

\subsection{Source and probe}
\label{sec:setup}
\begin{figure}[t]
\includegraphics[width=\columnwidth]{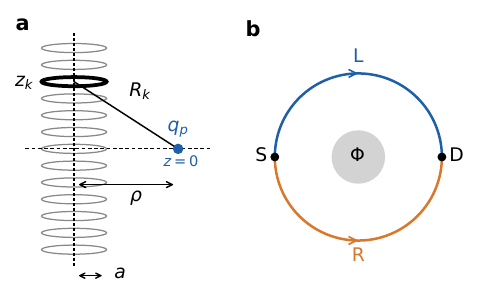}
\caption{Geometry. (a) Side view: the source is a stack of coaxial rings of radius $a$ at heights $z_k$; the probe $q_p$ moves in the plane $z=0$ at distance $\rho$ from the axis, at distance $R_k$ from the center of ring $k$. (b) Top view of the probe's plane: the two branches $L$ and $R$ of an interferometer share their endpoints $S$ and $D$ and enclose the source, of flux $\Phi$. The figure was drawn with Python code written by Claude (Anthropic) to the author's specification and checked by the author.}
\label{fig:geometry}
\end{figure}

The solenoid axis is the $z$ axis (Fig.~\ref{fig:geometry}). The winding is modeled by rings of radius $a$ at heights $z_k$, with $\nu$ rings per unit length and one mobile carrier per ring, of mass $m_c$ and charge $q_c$, at angle $\theta_k$. A static, cylindrically symmetric positive background makes the source neutral. The solenoid is long compared with every other length.

The probe is a point charge $q_p$ of mass $m$. As in an AB interferometer it moves in a plane perpendicular to the axis, which by translation invariance we take to be $z=0$, with polar coordinates $(\rho,\varphi)$ whose origin is on the axis, and $\rho>a$ at all times. Its trajectory is prescribed on each branch $b\in\{L,R\}$ of an interferometer, with common endpoints at which the probe is far from the solenoid, or at rest, at the initial and final times $t=0$ and $t=T$.

\subsection{Lagrangian}
\label{sec:lagrangian}
We keep the interaction of every pair of charges to order $v^2/c^2$, which is the Darwin Lagrangian~\cite{Darwin1920}; see also Refs.~\cite[Sec.~12.6]{Jackson1999}, \cite[Sec.~65]{LandauLifshitz1975} and \cite{Essen2009}. Retardation beyond this order is neglected, and so is radiation, which enters at order $v^3/c^3$ (condition c1). Carrier $k$ is at $\vec r_k=(a\cos\theta_k,a\sin\theta_k,z_k)$ with velocity $\vec v_k=a\dot\theta_k\hat\theta_k$. The Lagrangian of the carriers in the presence of the probe and the background is
\begin{align}
L={}&\sum_k\Big(\tfrac12I_c\dot\theta_k^2+\frac{I_ca^2\dot\theta_k^4}{8c^2}\Big)\notag\\
&+\sum_kq_c\big[\vec v_k\cdot\vec A_p(\vec r_k,t)-\phi_p(\vec r_k,t)\big]\notag\\
&+\sum_{k<l}\frac{\mu_0q_c^2}{8\pi r_{kl}}\big[\vec v_k\cdot\vec v_l+(\vec v_k\cdot\hat r_{kl})(\vec v_l\cdot\hat r_{kl})\big]\notag\\
&-\sum_{k<l}\frac{q_c^2}{4\pi\varepsilon_0r_{kl}}-\sum_kq_c\phi_b(\vec r_k)+L',
\label{eq:Ldarwin}
\end{align}
with $I_c=m_ca^2$, $\vec r_{kl}=\vec r_k-\vec r_l$, $\phi_b$ the potential of the background, and $L'$ the self-terms and the terms that do not involve the carriers. The probe's potentials are those of a slowly moving charge in the Coulomb gauge,
\begin{gather}
\phi_p=\frac{q_p}{4\pi\varepsilon_0R},\notag\\
\vec A_p=\frac{\mu_0q_p}{8\pi R}\big[\vec v_p+(\vec v_p\cdot\hat R)\hat R\big]\notag\\
\phantom{\vec A_p}=\frac{\mu_0q_p\vec v_p}{4\pi R}-\frac{\mu_0q_p}{8\pi}\nabla\Big(\frac{\vec v_p\cdot\vec R}{R}\Big),
\label{eq:probepot}
\end{gather}
with $\vec R=\vec r-\vec r_p(t)$. Here $\phi_p$ is the instantaneous Coulomb potential, and $\vec A_p$ is the Biot--Savart potential $\mu_0q_p\vec v_p/4\pi R$ plus a gradient that makes it transverse~\cite{Essen2009}; the second form follows from $\nabla(\vec v_p\cdot\vec R/R)=[\vec v_p-(\vec v_p\cdot\hat R)\hat R]/R$, with $\vec v_p$ held fixed.

Each carrier is rigidly confined to its ring, so that $\theta_k$ is its only coordinate. The forces normal to the ring are balanced by the confinement and do no work (condition c2). These include the whole magnetic Lorentz force $q_c\vec v_k\times\vec B$ on a carrier, which for motion along the ring has no tangential component: the velocity-dependent terms of Eq.~\eqref{eq:Ldarwin} act on $\theta_k$ only through the tangential electric field they induce.

The first line of Eq.~\eqref{eq:Ldarwin} is the kinetic energy of the carriers with its leading relativistic correction. The correction is of relative order $v_c^2/c^2$, with $v_c=a\dot\theta_k$ the carrier's speed, and does not involve the probe. Since it depends on $\dot\theta_k$ only, it leaves $\theta_k$ cyclic: it changes neither the eigenstates nor the exact evolution found below, only the relation between a carrier's angular momentum and its current, at order $v_c^2/c^2$. We drop it. The next two lines contain the interactions that matter.

The second line is the Darwin interaction of the carriers with the probe, written with the probe's potentials. Equivalently, it can be written as the overlap of the probe's and the carrier's fields, $\mathcal L_{\text{int}}=-\varepsilon_0\vec E_p\cdot\vec E_c+\vec B_p\cdot\vec B_c/\mu_0$, a form proposed by Livens~\cite{Livens1916} and recently reintroduced by Saldanha, who showed that it is equivalent to the usual coupling to the potentials~\cite{Saldanha2016}. Because it derives from the overlap of the two fields, the same term can also be written with the carrier's potentials at the position of the probe; this reciprocity is used in Sec.~\ref{sec:reciprocity}. Its form on a ring is the subject of Sec.~\ref{sec:flux}.

The third line is the interaction of two moving carriers at order $v^2/c^2$: the Amp\`ere interaction of their current elements, through the Biot--Savart field of each at the other, together with a correction due to the retardation of their Coulomb interaction~\cite{Darwin1920,Essen2009}. For two carriers on coaxial rings, averaged over their relative angle, this interaction is the mutual-inductance energy $M_{kl}I_kI_l$ of the two rings, with $I_k=q_c\dot\theta_k/2\pi$ the current of carrier $k$ and $M_{kl}$ Neumann's mutual inductance~\cite[Sec.~5.17]{Jackson1999}; the retardation correction drops out of the average, as it drops out of the inductance coefficients of closed circuits, because it has zero circulation~\cite{Essen2009}. We neglect the parts of the carrier--carrier interactions, magnetic and Coulomb, that depend on the carriers' relative angles (condition c3). They describe correlations between the positions of the carriers, and their expectation values vanish for carriers of uniform density. The mutual-inductance energy is quadratic in the velocities, so it acts as inertia, not as potential energy. It is the magnetic energy of the solenoid's current, and for a winding of many carriers it far exceeds their kinetic energy: the inertia of the current is magnetic~\cite{Darwin1936,Essen2009,Boyer2015,Boyer2023}, as in the textbook analogy between self-inductance and mass~\cite[pp.~17-11--17-12]{FeynmanII} and in the kinetic and geometric inductances of a winding~\cite{MeserveyTedrow1969}. In a long, densely wound stack, with length $\ell\gg\rho$, many rings within a radius ($\nu a\gg1$) and the probe's plane far from both ends (condition c4), every ring has the same surroundings. When, in addition, the mean currents of the rings are uniform along the axis, exactly or after averaging over the rings within about $\rho$ of the probe's plane (condition c5), the mutual-inductance energy is shared equally among the rings and can be absorbed into a single effective moment of inertia $I_{\text{eff}}$ of each carrier, almost entirely magnetic in origin. For the first-order phase, and hence for the AB phase (Sec.~\ref{sec:sum}), this lumping is harmless, since the phase involves the inertia only through the rings' currents (Sec.~\ref{sec:hamiltonian}). For the source's response to the probe, which varies along the axis over a length of order $\rho$, it holds in the far field, $\rho\gg a$.

The last line of Eq.~\eqref{eq:Ldarwin} collects the electrostatic and self-terms. The average of the carriers' Coulomb interaction over their relative angles is the energy of uniformly charged rings, which the background, distributed like the carriers' mean charge, cancels; for a continuous background the mismatch is on the scale of the ring spacing and negligible when $\nu\rho\gg1$. The angle-dependent remainder is neglected under condition c3. The carrier--background term does not depend on $\theta_k$, by cylindrical symmetry. In $L'$, the divergent self-interaction of each point carrier is absorbed into $m_c$, which from here on, like $I_c$, denotes the renormalized value; the probe--background interaction cancels the ring average of the probe's Coulomb interaction with the carriers; and the background's self-energy is a constant.

\subsection{The flux coupling}
\label{sec:flux}
We now introduce the key step of this work: an exact rewriting of the probe--carrier term of Eq.~\eqref{eq:Ldarwin} on a ring. It isolates the flux of the probe's magnetic field through the ring, which, under conditions c2 and c6, becomes the single quantity through which the probe acts on the source in everything that follows.

With $\vec v_k=a\dot\theta_k\hat\theta_k$, the magnetic part of the probe--carrier term is $q_c\vec v_k\cdot\vec A_p=q_c\dot\theta_k f_k(\theta_k,t)$, where $f_k=aA_{p,\theta}$ is the tangential component on ring $k$ of the probe's vector potential, Eq.~\eqref{eq:probepot}, a periodic function of $\theta_k$ that depends on time through the probe's position and velocity, $f_k=f_k(\theta_k;\vec r_p(t),\vec v_p(t))$.

We separate the mean of $f_k$ over the ring from the rest,
\begin{equation}
f_k=\bar f_k+\partial_\theta\chi_k,\qquad \chi_k(\theta,t)=\int_0^\theta\big(f_k-\bar f_k\big)\,d\theta',
\label{eq:split}
\end{equation}
with $\bar f_k$ the average of $f_k$ over the ring. Since $f_k-\bar f_k$ has zero mean, $\chi_k$ is single valued on the ring; in Fourier terms, $\bar f_k$ is the $m=0$ mode of $f_k$, and $\chi_k$ collects the modes $m\neq0$, divided by $im$. The mean is a flux: the probe never crosses the disk bounded by the ring ($\rho>a$), so $\vec A_p$ is smooth on it, and by Stokes' theorem its mean is the flux of the probe's magnetic field through ring $k$,
\begin{equation}
\Lambda_k\equiv2\pi\bar f_k=\oint_{\text{ring }k}\vec A_p\cdot d\vec l=\int_{\text{disk }k}\vec B_p\cdot\hat z\,dS .
\label{eq:Lambdadef}
\end{equation} The split involves no average taken by hand: a carrier of uniform density, such as an angular-momentum eigenstate, samples $f_k$ evenly around the ring, so that at first order only its mean $\Lambda_k/2\pi$ acts, in any gauge.

Since the probe's motion is prescribed ($\vec r_p(t)$ and $\vec v_p(t)$ are given explicit functions of time), $\chi_k$, like $f_k$, depends only on $\theta$ and $t$, and along the carrier's motion $d\chi_k/dt=\dot\theta_k\partial_\theta\chi_k+\partial_t\chi_k$, where $\partial_t\chi_k=\dot{\vec r}_p\cdot\nabla_{\vec r_p}\chi_k+\dot{\vec v}_p\cdot\nabla_{\vec v_p}\chi_k$ carries the probe's motion, so that the probe--carrier term of Eq.~\eqref{eq:Ldarwin} can be written identically as
\begin{gather}
q_c\big[\vec v_k\cdot\vec A_p-\phi_p\big]=\frac{q_c}{2\pi}\,\dot\theta_k\Lambda_k-V_k+\frac{d}{dt}\big(q_c\chi_k\big),\label{eq:identity}\\
V_k(\theta_k,t)=q_c\big(\phi_p+\partial_t\chi_k\big).\notag
\end{gather}

Its last term is a total time derivative. Classically it does not change the equations of motion. Quantum mechanically, removing it is the unitary transformation $\psi\to e^{-iq_c\chi_k/\hbar}\psi$ of the carrier's wave function. This is a legitimate transformation because $\chi_k$ is single valued, and it leaves no boundary phase over the passage: at $t=0$ and $t=T$ the probe is far from the source or at rest (Sec.~\ref{sec:setup}), so $\vec A_p$, and with it $\chi_k$, vanishes on the rings. The interaction of carrier $k$ with the probe is therefore
\begin{equation}
L_{p,k}=\frac{q_c}{2\pi}\,\dot\theta_k\,\Lambda_k-V_k(\theta_k,t).
\label{eq:Lpk}
\end{equation}

Both terms of Eq.~\eqref{eq:Lpk} are gauge invariant. Under $\vec A_p\to\vec A_p+\nabla g$, $\phi_p\to\phi_p-\partial_tg$, with $g$ single valued, $f_k$ changes by $\partial_\theta g$; its mean, $\Lambda_k$, is unchanged, $\chi_k\to\chi_k+g$, and $V_k$ is unchanged. Their physical content is seen in the tangential electric field on the ring, the only component that acts on a confined carrier:
\begin{equation}
E_\theta=-\frac1a\,\partial_\theta\phi_p-\partial_tA_{p,\theta}=-\frac{\dot\Lambda_k}{2\pi a}-\frac{1}{q_ca}\,\partial_\theta V_k .
\label{eq:Etheta}
\end{equation}
The first term is uniform around the ring, and its circulation is the whole Faraday electromotive force, $-\dot\Lambda_k$. The first term of Eq.~\eqref{eq:Lpk} is therefore the Faraday (flux-linkage) coupling, and $\Lambda_k$ is gauge invariant. The second term of Eq.~\eqref{eq:Etheta} is conservative, with zero circulation: $V_k$ is the potential of the part of the probe's tangential field that circulates nowhere, mainly its Coulomb field.

$V_k$ is the only part of the probe--carrier coupling that we shall drop, and its ring average and its angle-dependent part are justified separately. The ring average $\bar V_k(t)$ does not depend on $\theta_k$. It exerts no torque and causes no transitions; it multiplies every state of the carrier on a branch by the same phase, which could still differ between the two branches and shift the fringes (see Eq.~\eqref{eq:gamman}, Sec.~\ref{sec:hamiltonian}). It does not: its Coulomb part is canceled by the probe--background term in $L'$, because the source is neutral, and the rest, the ring average of $q_c\partial_t\chi_k$, integrates over the passage to the change of the ring average of $q_c\chi_k$, which is zero since $\chi_k$ vanishes at $t=0$ and $t=T$. The angle-dependent part, $V_k-\bar V_k$, exerts a torque $-\partial_\theta V_k$, whose expectation value vanishes for a carrier of uniform density, since $\partial_\theta V_k$ integrates to zero around the ring. We neglect $V_k$ (condition c6). This is exact at first order for carriers of uniform density. For localized carriers, and at second order, $V_k$ exerts electrostatic torques and polarizes the source; these effects do not depend on the sign of the carriers' currents, so they cannot shift the phase in proportion to $\Phi$ (Sec.~\ref{sec:hamiltonian}), and they are treated separately.

\subsection{Source Hamiltonian and exact evolution}
\label{sec:hamiltonian}
Sections~\ref{sec:lagrangian} and~\ref{sec:flux} introduced six conditions: the Darwin order (condition c1), the rigid confinement of the carriers (condition c2), the neglect of the correlations between carriers (condition c3), a long, dense stack (condition c4), uniform mean currents (condition c5), and the neglect of $V_k$ (condition c6). In addition, the condition on the endpoints of the probe's paths is used where total derivatives are dropped, and the far field $\rho\gg a$ only in estimates. Under conditions c1--c6 the Lagrangian~\eqref{eq:Ldarwin} reduces to a sum over independent rings. The relativistic correction and the electrostatic terms drop out (Sec.~\ref{sec:lagrangian}); the probe--carrier term takes the form~\eqref{eq:Lpk} on each ring, with $V_k$ neglected; and the carrier--carrier magnetic terms are absorbed into the effective inertia $I_{\text{eff}}$ (Sec.~\ref{sec:lagrangian}):
\begin{equation}
L_s=\sum_k\Big[\tfrac12I_{\text{eff}}\dot\theta_k^2+I_k\Lambda_k\Big],\qquad I_k=\frac{q_c\dot\theta_k}{2\pi},
\label{eq:Lsource}
\end{equation}
in which each ring interacts with the probe through its current times the probe's flux through it. The canonical angular momentum of carrier $k$ is
\begin{equation}
p_k=\frac{\partial L_s}{\partial\dot\theta_k}=I_{\text{eff}}\dot\theta_k+\frac{q_c}{2\pi}\Lambda_k ,
\label{eq:pk}
\end{equation}
and the Hamiltonian is
\begin{equation}
H_k(t)=\frac{1}{2I_{\text{eff}}}\Big(\hat p_k-\frac{q_c}{2\pi}\Lambda_k(t)\Big)^2,\qquad \hat p_k=-i\hbar\,\partial_{\theta_k}.
\label{eq:Hk}
\end{equation}
$H_k$ depends only on the canonical angular momentum $\hat p_k$: the angle $\theta_k$ is cyclic, and $[H_k(t),H_k(t')]=0$. Its eigenstates are the angular-momentum eigenstates, the same at all times, with instantaneous eigenvalues
\begin{gather}
\psi_n(\theta_k)=\frac{e^{in\theta_k}}{\sqrt{2\pi}},\qquad n\in\mathbb Z,\notag\\
E_n(t)=\frac{1}{2I_{\text{eff}}}\Big(n\hbar-\frac{q_c}{2\pi}\Lambda_k(t)\Big)^2.
\label{eq:eigen}
\end{gather}
The evolution operator on branch $b$ is therefore exactly
\begin{equation}
U_k^{(b)}=\exp\Big[-\frac{i}{\hbar}\int_0^TH_k^{(b)}(t)\,dt\Big],
\label{eq:Uk}
\end{equation}
with no time ordering, diagonal in these states, for any initial state of the carrier and with no adiabatic approximation. Expanding,
\begin{equation}
H_k=\frac{\hat p_k^2}{2I_{\text{eff}}}-\frac{q_c\hat p_k}{2\pi I_{\text{eff}}}\Lambda_k+\frac{q_c^2}{8\pi^2I_{\text{eff}}}\Lambda_k^2 ,
\label{eq:Hexp}
\end{equation}
which contains exactly the orders $q_p^0$, $q_p^1$ and $q_p^2$. The first-order term has a direct meaning. It is $-\hat p_k$ times $q_c\Lambda_k(t)/2\pi I_{\text{eff}}$, and $\hat p_k$, the canonical angular momentum of carrier $k$ about the axis, is the generator of its rotations. Since $H_k$ commutes with itself at different times, the evolution operator factorizes, and its first-order factor is $\exp(i\beta_k\hat p_k/\hbar)$, with
\begin{equation}
\beta_k^{(b)}=\frac{q_c}{2\pi I_{\text{eff}}}\int_0^T\Lambda_k^{(b)}\,dt :
\label{eq:rotangle}
\end{equation}
a rotation of the carrier about the axis by the angle $-\beta_k$. On an eigenstate this rotation is a phase, $n\beta_k$: the first-order phase of a ring is the carrier's angular momentum times the angle through which the probe rotates it; summed over rings it gives the AB phase (Sec.~\ref{sec:sum}). In terms of the current, below, this structure is less visible; Sec.~\ref{sec:product} returns to it. The eigenstate $n$ acquires on branch $b$ the phase
\begin{equation}
\gamma_n^{(b)}=-\frac{E_n^0T}{\hbar}+\frac{\bar I_n}{\hbar}\int_0^T\Lambda_k^{(b)}dt-\frac{q_c^2}{8\pi^2I_{\text{eff}}\hbar}\int_0^T\big(\Lambda_k^{(b)}\big)^2dt,
\label{eq:gamman}
\end{equation}
where $E_n^0=n^2\hbar^2/2I_{\text{eff}}$ is the eigenvalue~\eqref{eq:eigen} without the probe, and
\begin{equation}
\bar I_n=\frac{q_c\,n\hbar}{2\pi I_{\text{eff}}}
\label{eq:PhiAB}
\end{equation}
is the current of a carrier in state $n$. The three terms of Eq.~\eqref{eq:gamman} are the free phase, the first-order phase and a second-order diamagnetic phase, which does not depend on the carrier's state. The first-order phase involves $I_{\text{eff}}$ only through the current $\bar I_n$, which is why the lumping of Sec.~\ref{sec:lagrangian} does not affect it.

The canonical angular momentum $p_k$ is conserved, while the kinetic angular momentum $I_{\text{eff}}\dot\theta_k=p_k-q_c\Lambda_k/2\pi$ changes transiently under the Faraday electromotive force and returns to its initial value after the passage. This is Busch's theorem~\cite{Busch1926} for the ring: conservation of $p_k$ is Faraday's law integrated over time. Quantum mechanically, the probe causes no transitions between angular-momentum states; it only shifts the eigenvalues of the kinetic angular momentum.

\subsection{The carriers' states}
\label{sec:states}
The source is prepared in a product state over the rings. Each carrier is in one of two kinds of state. It may be in an angular-momentum eigenstate $|n_k\rangle$, which it keeps on both branches, acquiring the phase~\eqref{eq:gamman}; the current of ring $k$ is then the eigenvalue $\bar I_k\equiv\bar I_{n_k}$ of Eq.~\eqref{eq:PhiAB}. Or it may be in a superposition $|\xi_k\rangle=\sum_nc_n|n\rangle$, for instance a wave packet localized in angle, each eigenstate of which evolves independently and acquires its own phase~\eqref{eq:gamman}. Section~\ref{sec:rings} treats eigenstates first and superpositions when the rings are summed (Sec.~\ref{sec:sum}).

%======================================================================
\section{The phase ring by ring}
\label{sec:rings}

\subsection{The probe's flux through one ring}
The flux through ring $k$ is the circulation~\eqref{eq:Lambdadef} of the probe's vector potential~\eqref{eq:probepot} around the ring. The second term of Eq.~\eqref{eq:probepot} is the gradient of a function that is single valued on the ring, so its circulation vanishes, and only the Biot--Savart part contributes. With the probe at $\vec r_p=(\rho\cos\varphi,\rho\sin\varphi,0)$, moving with velocity $\vec v_p=v_\rho\hat\rho+v_\varphi\hat\varphi$, and a point of ring $k$ at $(a\cos\theta,a\sin\theta,z_k)$ (Fig.~\ref{fig:geometry}a), with $\theta$ an integration variable, not the carrier's angle $\theta_k$, write $\theta'=\theta-\varphi$ and let $R=|\vec r-\vec r_p|$ be the distance from the probe to that point; then
\begin{gather}
R^2=a^2+\rho^2+z_k^2-2a\rho\cos\theta',\notag\\
\vec v_p\cdot d\vec l=a\,\big(v_\varphi\cos\theta'-v_\rho\sin\theta'\big)\,d\theta' .
\label{eq:ringgeom}
\end{gather}
with $d\vec l=a\hat\theta\,d\theta=a(-\sin\theta,\cos\theta,0)\,d\theta$ the line element of the ring, $\hat\rho=(\cos\varphi,\sin\varphi,0)$, $\hat\varphi=(-\sin\varphi,\cos\varphi,0)$, and $d\theta=d\theta'$ at fixed $\varphi$. Since $R$ is even in $\theta'$, the $v_\rho$ term integrates to zero, and
\begin{gather}
\Lambda_k=\frac{\mu_0q_p}{4\pi}\oint_{\text{ring }k}\frac{\vec v_p\cdot d\vec l}{R}=\frac{\mu_0q_p}{4\pi}\,v_\varphi\,F(\rho,z_k),\label{eq:Lambda}\\
F(\rho,z)=\int_0^{2\pi}\frac{a\cos\theta\,d\theta}{\sqrt{a^2+\rho^2+z^2-2a\rho\cos\theta}},\label{eq:F}
\end{gather}
where $v_\varphi=\rho\dot\varphi$ is the probe's azimuthal velocity and $z$ is the height of the ring above the probe's plane. Only $v_\varphi$ couples: radial motion links no net flux through a coaxial ring. The kernel $F$ is positive and even in $z$, so that rings above and below the probe's plane contribute equally, and it can be written in closed form in terms of complete elliptic integrals~\cite[Sec.~5.5]{Jackson1999}. Only its far-field form is needed below. When the probe is far from ring $k$ compared with the ring's radius, $R_k\gg a$, with $R_k=(\rho^2+z_k^2)^{1/2}$ the distance from the probe to the center of ring $k$ (Fig.~\ref{fig:geometry}a), expanding the integrand of Eq.~\eqref{eq:F} in $a/R_k$ gives $F(\rho,z_k)\simeq\pi a^2\rho/R_k^3$, with relative corrections of order $(a/R_k)^2$. The probe's magnetic field is then nearly uniform over the disk of ring $k$, and the flux~\eqref{eq:Lambdadef} is the ring's area times the axial field at its center, $\Lambda_k\simeq\pi a^2B_{p,z}$. For $\rho\gg a$ every ring is in the far field.

\subsection{One ring: a geometric phase}
\label{sec:onering}
Let ring $k$ be in the eigenstate $|n_k\rangle$, with current $\bar I_k$ (Sec.~\ref{sec:states}). By Eq.~\eqref{eq:gamman} its phase on branch $b$ has three parts: the free phase $-E_n^0T/\hbar$, which is the same on both branches; the diamagnetic phase, of second order in $q_p$ (Sec.~\ref{sec:zeroflux}); and the first-order phase $(\bar I_k/\hbar)\int_0^T\Lambda_k^{(b)}dt$, which we now evaluate. By Eq.~\eqref{eq:Lambda}, $\Lambda_k\,dt=(\mu_0q_p/4\pi)F(\rho,z_k)\,v_\varphi dt$, and $v_\varphi dt=\rho\,d\varphi$ is the probe's azimuthal displacement. The time integral therefore becomes a line integral along the probe's path,
\begin{equation}
\gamma_k^{(b)}=\frac{\bar I_k}{\hbar}\int_0^T\Lambda_k^{(b)}dt=\frac{\bar I_k}{\hbar}\,\frac{\mu_0q_p}{4\pi}\int_{\text{path }b}\omega_k,
\label{eq:single}
\end{equation}
with the one-form $\omega_k=\rho F(\rho,z_k)\,d\varphi$. Equivalently, since $\bar I_k/\hbar=n_kq_c/2\pi I_{\text{eff}}$, the phase is $\gamma_k^{(b)}=n_k\beta_k^{(b)}$, with $\beta_k$ the rotation angle~\eqref{eq:rotangle}, which by Eq.~\eqref{eq:Lambda} is a line integral of the same one-form,
\begin{equation}
\beta_k^{(b)}=\frac{q_c}{2\pi I_{\text{eff}}}\,\frac{\mu_0q_p}{4\pi}\int_{\text{path }b}\omega_k .
\label{eq:beta}
\end{equation}
The phase, and with it the rotation of the carrier, is independent of the probe's speed, since a line integral does not depend on how the path is parametrized. On a single open path this integral says nothing yet about geometry; that requires comparing two paths with the same endpoints, as the two branches of an interferometer (Fig.~\ref{fig:geometry}b). The difference of their integrals is the integral of $\omega_k$ around the closed loop they form, and by Stokes' theorem it equals the integral of $d\omega_k$ over the area enclosed. The form $\omega_k$ is not closed: $d\omega_k=\partial_\rho[\rho F(\rho,z_k)]\,d\rho\wedge d\varphi$, which does not vanish; in the far field, for the ring in the probe's plane ($z_k=0$), $\rho F\simeq\pi a^2/\rho$ and $d\omega_k\simeq-(\pi a^2/\rho^2)\,d\rho\wedge d\varphi$. Two paths with the same endpoints and the same winding around the axis therefore give different phases: a single ring's phase depends on the shape of the path, not only on its endpoints and its winding.

The physical content of the non-closed form follows from reciprocity. The interaction of ring $k$ with the probe can be read either as the ring's current in the flux of the probe's field through it or as the probe's current element, $q_p\vec v_p$, in the ring's vector potential at the probe (Sec.~\ref{sec:joint}, Eq.~\eqref{eq:recip}):
\begin{equation*}
\bar I_k\Lambda_k=\bar I_k\oint_{\text{ring }k}\vec A_p\cdot d\vec l=q_p\,\vec v_p\cdot\vec A_k(\vec r_p),
\end{equation*}
where $\vec A_k$ is the vector potential of ring $k$ carrying its current $\bar I_k$. For the two branches $L$ and $R$ of an interferometer the closed loop is $C$, formed by $L$ followed by $R$ reversed, and Stokes' theorem gives for the difference $\gamma_k^{(L)}-\gamma_k^{(R)}$ of the phases~\eqref{eq:single}
\begin{equation}
\gamma_k[C]\equiv\gamma_k^{(L)}-\gamma_k^{(R)}=\frac{q_p}{\hbar}\oint_C\vec A_k\cdot d\vec l=\frac{q_p}{\hbar}\int_{S(C)}\vec B_k\cdot d\vec S ,
\label{eq:ringflux}
\end{equation}
the flux of ring $k$'s own magnetic field through a surface spanning the loop. This is gauge invariant, since it is a flux of $\vec B$. It is not quantized and it changes when the loop is deformed, because a single ring is a finite current loop whose field, including its return flux, is nonzero in the probe's plane. Ring by ring the phase is geometric: its ``curvature'' is the ring's own magnetic field, which is also the force that the ring exerts on the probe (Sec.~\ref{sec:velocity}). The structure parallels Berry's derivation of the AB phase as a geometric phase of a charge in a box carried around the flux line~\cite{Berry1984}, with the connection playing the role of the vector potential and the curvature that of the field; here it is seen from the source's side. On the source side itself there is no Berry phase: the source's eigenstates never change, because $H_k$ depends only on $\hat p_k$, and all the geometry lies in the space of the probe's paths. Seen from the source, the first-order phase is thus a sum of ordinary geometric phases, one per ring, each with its own curvature $\vec B_k$; it becomes topological, and equal to the AB phase, only in the sum, where these curvatures cancel outside the solenoid (Sec.~\ref{sec:sum}).

Equation~\eqref{eq:ringflux} is the form in which the per-ring statement is physically meaningful. Along an open path, $\int\bar I_k\Lambda_k\,dt$ equals the line integral of $\vec A_k$ in the Biot--Savart (Coulomb) gauge, which is the gauge built into the Darwin Lagrangian. A change of gauge adds a total time derivative to the Lagrangian and an endpoint term to the open-path phase, in agreement with the conclusion that the phase of a non-closed path is not observable~\cite{Hayashi2023,Saldanha2024,Wakamatsu2024}. We return to open paths in Sec.~\ref{sec:open}.

\subsection{The sum over rings: a topological phase}
\label{sec:sum}
\paragraph*{Eigenstates.} Let the source be in a product of eigenstates $|\{n_k\}\rangle$. The first-order phase on branch $b$ is then the sum of $n_k\beta_k^{(b)}$, Eq.~\eqref{eq:single}, over the rings,
\begin{equation}
\sum_k\gamma_k^{(b)}=\frac{\mu_0q_p}{4\pi\hbar}\int_{\text{path }b}\Big[\sum_k\bar I_k\,F(\rho,z_k)\Big]\rho\,d\varphi .
\label{eq:sumpath}
\end{equation}
All the dependence on the source is in the bracket. With a uniform current, $\bar I_k=\bar I$ for all $k$ (condition c5), the bracket is $\bar I\sum_kF(\rho,z_k)$. For a long solenoid with many rings within a radius (condition c4), the sum over rings becomes an integral over their heights, $\sum_k\to\nu\int dz$; for $\nu\rho\gg1$ the discreteness of the rings changes the result only by an exponentially small amount. What remains is the $z$ integral of the kernel~\eqref{eq:F}, which is elementary. Integrating over $z$ first, with $D(\theta)=a^2+\rho^2-2a\rho\cos\theta$,
\begin{equation}
\int_{-L}^{L}\frac{dz}{\sqrt{D(\theta)+z^2}}=2\ln(2L)-\ln D(\theta)+O\big(D/L^2\big).
\label{eq:zint}
\end{equation}
The divergent term $2\ln(2L)$ does not depend on $\theta$; it multiplies $\int_0^{2\pi}\cos\theta\,d\theta=0$ (from the factor $a\cos\theta$ in Eq.~\eqref{eq:F}) and drops out. For $L\to\infty$,
\begin{equation*}
\int_{-\infty}^{\infty}F(\rho,z)\,dz=-a\int_0^{2\pi}\cos\theta\,\ln D(\theta)\,d\theta .
\end{equation*}
For $\rho>a$, write $D=\rho^2|1-(a/\rho)e^{i\theta}|^2$. With the series $\ln(1-u)=-\sum_{m\ge1}u^m/m$, valid for $|u|<1$,
\begin{align*}
\ln D&=2\ln\rho+2\,\mathrm{Re}\ln\big(1-(a/\rho)e^{i\theta}\big)\\
&=2\ln\rho-2\sum_{m\ge1}\frac{(a/\rho)^m}{m}\cos(m\theta).
\end{align*}
Since $\int_0^{2\pi}\cos\theta\cos(m\theta)\,d\theta=\pi\delta_{m1}$, only $m=1$ survives the $\theta$ integral, and $\int F\,dz=-a\cdot(-2)(a/\rho)\,\pi=2\pi a^2/\rho$. For $\rho<a$ the same steps with $a$ and $\rho$ exchanged give $2\pi\rho$. Hence
\begin{equation}
\int_{-\infty}^{\infty}F(\rho,z)\,dz=
\begin{cases}2\pi a^2/\rho, & \rho>a,\\ 2\pi\rho, & \rho<a.\end{cases}
\label{eq:Fint}
\end{equation}
As a check, the far-field form of $F(\rho,z)$, $\pi a^2\rho/(\rho^2+z^2)^{3/2}$, integrates to the same outside value. The outside value was obtained by Pearle and Rizzi for a circular path~\cite{PearleRizzi2017a}, and its far-field version underlies Vaidman's calculation~\cite{Vaidman2012}.

With Eqs.~\eqref{eq:single} and~\eqref{eq:Fint}, the one-form summed over the rings is
\begin{equation}
\sum_k\omega_k=\nu\,\rho\,d\varphi\int_{-\infty}^{\infty}F(\rho,z)\,dz=2\pi\nu a^2\,d\varphi\qquad(\rho>a).
\label{eq:sumform}
\end{equation}
It is closed: the factor $\rho$ from $v_\varphi dt=\rho\,d\varphi$ cancels the $1/\rho$ of Eq.~\eqref{eq:Fint}, and every dependence on the shape of the path has gone. With the solenoid's flux $\Phi=\mu_0\nu\pi a^2\bar I$, the field $\mu_0\nu\bar I$ inside it times the area $\pi a^2$, Eq.~\eqref{eq:sumpath} gives
\begin{gather}
\sum_k\gamma_k^{(b)}=\frac{\mu_0q_p\bar I}{4\pi\hbar}\,2\pi\nu a^2\,\Delta\varphi^{(b)}=\frac{q_p\Phi}{2\pi\hbar}\,\Delta\varphi^{(b)},\notag\\
\Delta\gamma_{AB}=\frac{q_p\Phi}{2\pi\hbar}\big(\Delta\varphi^{(L)}-\Delta\varphi^{(R)}\big)=\frac{q_p\Phi}{\hbar}\,w,
\label{eq:AB}
\end{gather}
where $\Delta\varphi^{(b)}$ is the total angle swept by the probe on branch $b$. The two branches share their endpoints, so $\Delta\varphi^{(L)}-\Delta\varphi^{(R)}=2\pi w$, with $w$ the winding number around the axis of the closed loop $C$ formed by $L$ followed by $R$ reversed (Sec.~\ref{sec:onering}). In an interferometer whose branches pass on opposite sides of the solenoid, $w=\pm1$ and the phase is $\pm q_p\Phi/\hbar$; if both pass on the same side, $w=0$ and there is no phase. The free phases are equal on the two branches and cancel in the difference. This is the AB phase.

In terms of Eq.~\eqref{eq:ringflux}, the sum of the rings' fluxes through any loop that does not enclose the solenoid vanishes, because the rings' outside fields cancel for a long, uniform stack; around a loop that encloses it the sum is $\Phi$. The topology of the AB phase is this cancellation, made visible ring by ring.

The source itself keeps no record of the passage. Each carrier stays in $|n_k\rangle$ on both branches and only acquires a phase, so the source's overlap between the branches has modulus exactly one. The carriers' kinetic currents differ between the branches while the probe passes, but they return to their initial values after it, and the probe's rotation of a carrier (Sec.~\ref{sec:product}) acts on a uniform density, $|\psi_n|^2=1/2\pi$, which no rotation changes. This is the situation of a source with sharp angular momentum in which, within condition c6, nothing local changes.

\paragraph*{Superpositions.} Now let each carrier be in a superposition $|\xi_k\rangle=\sum_nc_{k,n}|n\rangle$ of angular-momentum eigenstates, for instance a wave packet localized in angle, and let $p_k(n)=|c_{k,n}|^2$ be the probability of finding carrier $k$ in the state $n$. Each eigenstate $|n\rangle$ evolves as before and acquires its own phase $\gamma_n^{(b)}$, Eq.~\eqref{eq:gamman}, so that on branch $b$ the ring ends in
\begin{equation*}
U_k^{(b)}|\xi_k\rangle=\sum_nc_{k,n}\,e^{i\gamma_n^{(b)}}|n\rangle .
\end{equation*}
Since the phases differ from one $n$ to another, this is not the initial state times a phase: the passage changes the state of the ring, rotating the carrier by $-\beta_k^{(b)}$ (Sec.~\ref{sec:hamiltonian}).

Part of the phase is nevertheless common to all the eigenstates in the superposition, and it can be taken out of the sum. By Eqs.~\eqref{eq:gamman} and~\eqref{eq:single}, $\gamma_n^{(b)}=-E_n^0T/\hbar+n\beta_k^{(b)}+\gamma_{k,\text{dia}}^{(b)}$, with $\gamma_{k,\text{dia}}^{(b)}$ the last term of Eq.~\eqref{eq:gamman}, which does not depend on $n$. Let $\langle n\rangle_k=\sum_nn\,p_k(n)$ be the mean angular momentum of carrier $k$, in units of $\hbar$, and write $n=\langle n\rangle_k+(n-\langle n\rangle_k)$ in the first-order term. Then
\begin{gather}
U_k^{(b)}|\xi_k\rangle=e^{i(\langle n\rangle_k\beta_k^{(b)}+\gamma_{k,\text{dia}}^{(b)})}\,|\tilde\xi_k^{(b)}\rangle,\notag\\
|\tilde\xi_k^{(b)}\rangle=\sum_nc_{k,n}\,e^{-iE_n^0T/\hbar}\,e^{i(n-\langle n\rangle_k)\beta_k^{(b)}}|n\rangle .
\label{eq:ringsplit}
\end{gather}
The final state of the ring is a phase, of the same form as that of an eigenstate with $n_k$ replaced by its mean, times a state $|\tilde\xi_k^{(b)}\rangle$ that we call the ring's fluctuation state. In operator form, the first-order factor $e^{i\hat p_k\beta_k/\hbar}$ of the evolution (Sec.~\ref{sec:hamiltonian}) splits as
\begin{equation}
e^{i\hat p_k\beta_k/\hbar}=e^{i\langle\hat p_k\rangle\beta_k/\hbar}\,e^{i(\hat p_k-\langle\hat p_k\rangle)\beta_k/\hbar},
\label{eq:rotsplit}
\end{equation}
with $\langle\hat p_k\rangle=\hbar\langle n\rangle_k$: a phase set by the mean angular momentum, and a rotation about the mean, generated by the deviation $\hat p_k-\langle\hat p_k\rangle$. On an eigenstate the second factor is the identity, since $\hat p_k-\langle\hat p_k\rangle$ annihilates it, and the whole rotation is a phase. On a packet it displaces the carrier. Subtracting the mean is the choice for which the second factor carries no first-order phase, since its generator has zero mean; we return to this below.

The source starts in the product state $|S_0\rangle=\prod_k|\xi_k\rangle$ (Sec.~\ref{sec:states}), and each ring evolves independently, so on branch $b$ it ends in
\begin{equation}
|S_b\rangle=\prod_kU_k^{(b)}|\xi_k\rangle=e^{i\bar\gamma^{(b)}}\,e^{i\gamma_{\text{dia}}^{(b)}}\prod_k|\tilde\xi_k^{(b)}\rangle,
\label{eq:Sb}
\end{equation}
with $\gamma_{\text{dia}}^{(b)}=\sum_k\gamma_{k,\text{dia}}^{(b)}$ the second-order diamagnetic phase and $\bar\gamma^{(b)}$ the sum of the rings' common phases. This sum is evaluated exactly as for eigenstates. The current operator of carrier $k$ is $\hat I_k=q_c\hat p_k/2\pi I_{\text{eff}}$, with eigenvalues $\bar I_n$, Eq.~\eqref{eq:PhiAB}, and its mean is $\langle\hat I_k\rangle=q_c\hbar\langle n\rangle_k/2\pi I_{\text{eff}}$. With Eq.~\eqref{eq:beta},
\begin{align}
\bar\gamma^{(b)}&=\sum_k\langle n\rangle_k\beta_k^{(b)}\notag\\
&=\frac{\mu_0q_p}{4\pi\hbar}\int_{\text{path }b}\Big[\sum_k\langle\hat I_k\rangle F(\rho,z_k)\Big]\rho\,d\varphi ,
\label{eq:sumpathmean}
\end{align}
which is Eq.~\eqref{eq:sumpath} with the eigenvalues $\bar I_k$ replaced by the means $\langle\hat I_k\rangle$. Each term is, like the phase of a single ring in an eigenstate, geometric and path dependent (Sec.~\ref{sec:onering}). The steps from Eq.~\eqref{eq:sumpath} to Eq.~\eqref{eq:AB} apply unchanged. When the mean currents are uniform, $\langle\hat I_k\rangle=\langle\hat I\rangle$ (condition c5: uniform mean currents along the axis), and the stack is long and dense (condition c4: many rings within a radius, ends far from the probe's plane), the bracket is $\langle\hat I\rangle\,\nu\int F\,dz=2\pi\nu a^2\langle\hat I\rangle/\rho$ by Eq.~\eqref{eq:Fint}, and
\begin{equation}
\bar\gamma^{(b)}=\frac{q_p\langle\Phi\rangle}{2\pi\hbar}\,\Delta\varphi^{(b)},\qquad\langle\Phi\rangle=\mu_0\nu\pi a^2\langle\hat I\rangle .
\label{eq:ABmean}
\end{equation}
With Eq.~\eqref{eq:ABmean}, the final state~\eqref{eq:Sb} of the source on branch $b$ is
\begin{equation}
|S_b\rangle=e^{iq_p\langle\Phi\rangle\Delta\varphi^{(b)}/2\pi\hbar}\,e^{i\gamma_{\text{dia}}^{(b)}}\prod_k|\tilde\xi_k^{(b)}\rangle :
\label{eq:Sbmean}
\end{equation}
the phase of an eigenstate source with the mean currents, Eq.~\eqref{eq:AB} with the flux $\langle\Phi\rangle$ of the mean current, times the product of the rings' fluctuation states. As for an eigenstate, this phase is geometric only in the space of the probe's paths: in the source's Hilbert space it is the dynamical phase $-(1/\hbar)\int\langle H_k^{(1)}\rangle dt$ of the first-order term of Eq.~\eqref{eq:Hexp}, summed over the rings.

To see how the two factors of Eq.~\eqref{eq:Sb} enter the interference pattern, we follow the probe to the screen. Treat the probe semiclassically. Each branch $b=L,R$ is a stationary path of the probe's free action $S_p^0$. The deflection caused by the interaction (Sec.~\ref{sec:velocity}) changes the action only at second order, so at first order each branch can be taken along its unperturbed path $\vec r_b(t)$, from the beam splitter to a point $\vec r_D$ of the detection screen. Let $\psi_b(\vec r_D)$ be the probe's wave function at $\vec r_D$ carried by branch $b$ alone, without the source. Semiclassically it is $\psi_b(\vec r_D)=\mathcal A_b\,e^{iS_p^0[b]/\hbar}$, with $S_p^0[b]$ the free action along $\vec r_b(t)$ and $\mathcal A_b$ a slowly varying amplitude, set by the beam splitter and the spreading of the beam, that does not involve the source. Along branch $b$ the source evolves exactly under Eq.~\eqref{eq:Hk}, with the probe's flux $\Lambda_k^{(b)}(t)$ on that branch, from $|S_0\rangle$ to $|S_b\rangle$, Eq.~\eqref{eq:Sb}. At the screen the joint state of probe and source is therefore
\begin{equation}
\Psi(\vec r_D)=\psi_L(\vec r_D)\,|S_L\rangle+\psi_R(\vec r_D)\,|S_R\rangle ,
\label{eq:jointstate}
\end{equation}
Each term pairs the probe's amplitude at $\vec r_D$ along one branch with the final state of the source on that branch. Only the probe is detected, so the probability density of detecting it at $\vec r_D$, whatever the final state of the source, is $\langle\Psi(\vec r_D)|\Psi(\vec r_D)\rangle$:
\begin{equation}
P(\vec r_D)=|\psi_L|^2+|\psi_R|^2+2\,\mathrm{Re}\big[\psi_L\psi_R^*\,\langle S_R|S_L\rangle\big].
\label{eq:P}
\end{equation}
The source enters only through the overlap of its final states on the two branches~\cite{SternAharonovImry1990,Englert1996}. The phase of the overlap shifts the fringes, and its modulus multiplies their visibility, the contrast $\mathcal V=(P_{\max}-P_{\min})/(P_{\max}+P_{\min})$ of the fringes~\cite[Sec.~7.3.4, Eq.~(23)]{BornWolf1999},
\begin{equation*}
\mathcal V=\mathcal V_0\,|\langle S_R|S_L\rangle|,\qquad\mathcal V_0=\frac{2|\psi_L\psi_R|}{|\psi_L|^2+|\psi_R|^2},
\end{equation*}
with $\mathcal V_0$ the visibility without the source. For eigenstates the overlap is a phase of modulus one, as found above. By Eq.~\eqref{eq:Sbmean}, with $\Delta\varphi^{(L)}-\Delta\varphi^{(R)}=2\pi w$,
\begin{equation}
\langle S_R|S_L\rangle=e^{i(q_p\langle\Phi\rangle w/\hbar+\Delta\gamma_{\text{dia}})}\prod_k\langle\tilde\xi_k^{(R)}|\tilde\xi_k^{(L)}\rangle ,
\label{eq:overlapprod}
\end{equation}
with $\Delta\gamma_{\text{dia}}=\gamma_{\text{dia}}^{(L)}-\gamma_{\text{dia}}^{(R)}$. The common phases give the AB phase of the mean flux, exactly as for eigenstates, and the rings' fluctuation states give the rest.

The overlap of the fluctuation states of ring $k$ follows from Eq.~\eqref{eq:ringsplit}. The free phases are the same on both branches and cancel, and
\begin{align}
\langle\tilde\xi_k^{(R)}|\tilde\xi_k^{(L)}\rangle&=\sum_np_k(n)\,e^{i(n-\langle n\rangle_k)\Delta\beta_k}\notag\\
&=e^{-i\langle n\rangle_k\Delta\beta_k}\mathcal G_k(\Delta\beta_k),
\label{eq:ringoverlap}
\end{align}
with $\mathcal G_k(\beta)=\sum_np_k(n)\,e^{in\beta}$ and
\begin{equation}
\Delta\beta_k=\beta_k^{(L)}-\beta_k^{(R)}=\frac{q_c}{2\pi I_{\text{eff}}}\,\frac{\mu_0q_p}{4\pi}\oint_C\omega_k ,
\label{eq:Dbeta}
\end{equation}
by Eq.~\eqref{eq:beta}: the two branches share their endpoints, so the difference of the line integrals of ring $k$'s one-form along them is its integral around the loop $C$ formed by $L$ followed by $R$ reversed (Sec.~\ref{sec:onering}). The overlap~\eqref{eq:ringoverlap} is the average, over the distribution of the carrier's angular momentum, of the phase factor $e^{i(n-\langle n\rangle_k)\Delta\beta_k}$. For an eigenstate it is one.

The function $\mathcal G_k(\beta)$ is the average of $e^{in\beta}$ over the distribution $p_k(n)$. In probability theory such an average, regarded as a function of $\beta$, is the characteristic function of the distribution~\cite[Sec.~I.2]{vanKampen2007}: it is the Fourier transform of the distribution and determines it completely. It equals one at $\beta=0$, and its derivatives there give the moments, $\langle n^m\rangle_k=(-i\,d/d\beta)^m\mathcal G_k|_{\beta=0}$. For small $\beta$ it is convenient to expand its logarithm rather than $\mathcal G_k$ itself; the coefficients of that expansion are the cumulants $\kappa_{m,k}$ of the distribution~\cite{vanKampen2007,Kubo1962},
\begin{align}
\ln\mathcal G_k(\beta)&=\sum_{m\ge1}\frac{(i\beta)^m}{m!}\,\kappa_{m,k}\notag\\
&=i\langle n\rangle_k\beta-\tfrac12\Delta n_k^2\beta^2\notag\\
&\quad-\tfrac{i}{6}\kappa_{3,k}\beta^3+\tfrac{1}{24}\kappa_{4,k}\beta^4+\dots
\label{eq:cumulant}
\end{align}
The first cumulant is the mean $\langle n\rangle_k$; the second is the variance, $\Delta n_k^2=\sum_n(n-\langle n\rangle_k)^2p_k(n)$; the third, $\kappa_{3,k}=\sum_n(n-\langle n\rangle_k)^3p_k(n)$, measures the asymmetry of the distribution about its mean, and the fourth its departure from a Gaussian. For a Gaussian distribution all cumulants beyond the second vanish. The factor $e^{-i\langle n\rangle_k\beta}$ in Eq.~\eqref{eq:ringoverlap} removes the first term of Eq.~\eqref{eq:cumulant}, the only one that is linear in $\beta$; this is the sense in which the fluctuation state carries no first-order phase. Since the cumulants are real, the remaining odd terms are imaginary and the even terms real, and
\begin{gather}
\arg\langle\tilde\xi_k^{(R)}|\tilde\xi_k^{(L)}\rangle=-\tfrac16\kappa_{3,k}\Delta\beta_k^3+\dots,\notag\\
|\langle\tilde\xi_k^{(R)}|\tilde\xi_k^{(L)}\rangle|=\exp\big(-\tfrac12\Delta n_k^2\Delta\beta_k^2+\tfrac1{24}\kappa_{4,k}\Delta\beta_k^4+\dots\big).
\label{eq:argmod}
\end{gather}
The fluctuation states thus add to the AB phase only a phase of order $\kappa_{3,k}\Delta\beta_k^3$ per ring, which vanishes for distributions of $n$ symmetric about their mean. The mean-current treatments of the source~\cite{ACR2016,PearleRizzi2017a,MarlettoVedral2020} are thereby recovered as statements about means, not as approximations. The moduli multiply, and the visibility is
\begin{equation}
\mathcal V=\mathcal V_0\exp\Big(-\tfrac12\sum_k\Delta n_k^2\,\Delta\beta_k^2\Big),
\label{eq:visibility}
\end{equation}
up to relative corrections of order $\kappa_{4,k}\Delta\beta_k^4$. The loss has a direct picture. By Eq.~\eqref{eq:rotsplit}, the fluctuation state of ring $k$ on branch $b$ is the packet rotated by $-\beta_k^{(b)}$ about its mean, so the two fluctuation states are the same packet rotated by angles that differ by $\Delta\beta_k$, and the modulus of their overlap is that of the packet with itself displaced by $\Delta\beta_k$. For a minimum-uncertainty packet of angular width $\sigma_{\theta,k}\ll1$, $\Delta n_k=1/2\sigma_{\theta,k}\gg1$ and the distribution of $n$ is Gaussian to a good approximation, so the cumulants beyond the second vanish and Eqs.~\eqref{eq:argmod} hold without corrections. The factor of ring $k$ is then $\exp(-\Delta\beta_k^2/8\sigma_{\theta,k}^2)$, the overlap of two Gaussian packets of width $\sigma_{\theta,k}$ displaced by $\Delta\beta_k$.

The phase and the visibility depend on the paths in different ways. By Eqs.~\eqref{eq:ringflux} and~\eqref{eq:Dbeta}, $\Delta\beta_k$ is proportional to the flux of ring $k$'s own magnetic field per unit current through the loop $C$ formed by the probe's two branches (Sec.~\ref{sec:onering}). The phase involves these fluxes linearly, weighted by the mean currents, $\sum_k\langle n\rangle_k\Delta\beta_k$, and for a long, uniform stack their sum cancels outside the solenoid, leaving a topological result. The visibility~\eqref{eq:visibility} involves their squares, $\sum_k\Delta n_k^2\Delta\beta_k^2$, and a sum of squares cannot cancel: each ring contributes a positive amount, set by the flux of its own field through $C$, which depends on the shape of the loop. The phase is topological; the loss of visibility depends on the paths.

Two further properties of the loss follow. First, it does not depend on the source's current. The rotation angle $\beta_k$ does not depend on the carrier's state, so $\Delta\beta_k$ is the same for any mean angular momentum, and a source at zero flux records the passage exactly as one at finite flux (Sec.~\ref{sec:zeroflux}). Second, it vanishes for a macroscopic solenoid. Since the inertia is magnetic, $I_{\text{eff}}$ grows in proportion to the number $\nu$ of rings per unit length (Sec.~\ref{sec:lagrangian}), and by Eq.~\eqref{eq:Dbeta} each $\Delta\beta_k$ falls as $1/\nu$. The rings that contribute are those within a distance of order $\rho$ of the probe's plane, about $\nu\rho$ of them, so at fixed $\Delta n_k$ the sum $\sum_k\Delta n_k^2\Delta\beta_k^2$ falls as $1/\nu$. The which-path information carried by the source thus vanishes as the solenoid becomes macroscopic, which is Vaidman's condition that the shift be smaller than the position uncertainty~\cite{Vaidman2012}, now summed over the carriers.

\paragraph*{Conditions.}\label{sec:conditions} Topology requires conditions c4 and c5, with condition c5 applying to the currents $\bar I_k$ of eigenstates or to the means $\langle\hat I_k\rangle$ of superpositions. A solenoid whose ends are near the probe, or whose mean current varies along the axis, has field outside: the sum $\sum_k\bar I_kF(\rho,z_k)$ then depends on $\rho$, and the phase depends on the path. Two different things can make the observed interference deviate from a shift $q_p\Phi w/\hbar$ at full visibility, and they should be kept apart: a mean current that is not uniform along the axis, which shifts the phase by a non-topological amount through the fringe field; and localization of the carriers, which leaves the phase topological but reduces the visibility. Localization changes what the source records, not the AB phase. The two properties that make the AB effect ideal thus have different origins. Topology comes from the cancellation of the rings' outside fields in the sum of their fluxes, and requires uniform mean currents. Full visibility comes from the division of the source into many weakly coupled carriers, whose squared contributions fall as $1/\nu$. A macroscopic, uniform solenoid has both. A non-uniform one at large $\nu$ has full visibility and a path-dependent phase, and a uniform one of few, localized carriers has a topological phase at reduced visibility.

\paragraph*{Current loops versus flux tubes.} Li, Hansson and Ku decomposed the magnetic field along its field lines, into closed flux tubes; by Amp\`ere's law each tube contributes a topological piece~\cite{LiHanssonKu2022}. Here the source is decomposed along its currents, into rings, and each ring contributes a geometric, path-dependent piece, Eq.~\eqref{eq:ringflux}. The totals agree. The two decompositions answer different questions: the flux-tube decomposition makes the topology manifest piece by piece, while the current-loop decomposition follows the physical constituents of the source, whose individual contributions are not topological and become so only collectively.

%======================================================================
\section{One interaction, two readings}
\label{sec:recip}

\subsection{The joint Lagrangian}
\label{sec:joint}
So far the probe's motion was prescribed. Adding its kinetic term to Eq.~\eqref{eq:Lsource} and writing the flux with Eq.~\eqref{eq:Lambda}, the Lagrangian of probe and source is
\begin{equation}
L=\tfrac12mv_p^2+\sum_k\tfrac12I_{\text{eff}}\dot\theta_k^2+\frac{\mu_0q_p}{4\pi}\,v_\varphi\sum_kI_kF(\rho,z_k).
\label{eq:Ljoint}
\end{equation}
The probe--source interaction is a single term, bilinear in the probe's azimuthal velocity and the ring currents. The kernel $F$ that multiplies them is symmetric between the two partners. On the source side it gives the probe's flux through ring $k$, Eq.~\eqref{eq:Lambda}: $\Lambda_k=\oint_{C_k}\vec A_p\cdot d\vec l=(\mu_0q_p/4\pi)v_\varphi F(\rho,z_k)$, with $C_k$ the ring. On the probe side it gives the vector potential of ring $k$ at the probe. Ring $k$, carrying the current $I_k$, has the Biot--Savart potential
\begin{equation}
\vec A_k(\vec r)=\frac{\mu_0I_k}{4\pi}\oint_{C_k}\frac{d\vec l'}{|\vec r-\vec r'|},\qquad d\vec l'=a\,\hat\theta(\theta)\,d\theta .
\label{eq:Ak}
\end{equation}
At the probe, $\vec r_p=(\rho\cos\varphi,\rho\sin\varphi,0)$, the distance to the point $\theta$ of the ring at height $z_k$ is $|\vec r_p-\vec r'|=[a^2+\rho^2+z_k^2-2a\rho\cos(\theta-\varphi)]^{1/2}$, and the ring's tangent has the components $\hat\theta(\theta)\cdot\hat\varphi=\cos(\theta-\varphi)$, $\hat\theta(\theta)\cdot\hat\rho=-\sin(\theta-\varphi)$ and $\hat\theta(\theta)\cdot\hat z=0$ along the probe's local axes. Hence
\begin{gather}
A_{k,\varphi}=\frac{\mu_0I_k}{4\pi}\int_0^{2\pi}\frac{a\cos(\theta-\varphi)\,d\theta}{|\vec r_p-\vec r'|}=\frac{\mu_0I_k}{4\pi}F(\rho,z_k),\notag\\
A_{k,\rho}=-\frac{\mu_0I_k}{4\pi}\int_0^{2\pi}\frac{a\sin(\theta-\varphi)\,d\theta}{|\vec r_p-\vec r'|}=0,\qquad A_{k,z}=0.
\label{eq:Akcomp}
\end{gather}
The axial component vanishes because the current flows in the plane of the ring, so that $d\vec l'$ has no $z$ component. The radial component vanishes because the ring is a circle: its integrand is odd under $\theta-\varphi\to-(\theta-\varphi)$, the reflection through the plane that contains the axis and the probe, which maps the ring onto itself. Only the azimuthal component remains, and it contains the same $F$ as $\Lambda_k$: both are Neumann's double line integral with the kernel $1/|\vec r-\vec r'|$, between the ring and the probe's current element $q_p\vec v_p$. Radial motion of the probe contributes to neither side: to $\Lambda_k$ because its integrand is odd in $\theta'$, Eq.~\eqref{eq:ringgeom}, and to $\vec v_p\cdot\vec A_k$ because $A_{k,\rho}=0$; the two statements are the same integral. The interaction can therefore be read in two ways,
\begin{equation}
I_k\oint_{C_k}\vec A_p\cdot d\vec l\;=\;q_p\,\vec v_p\cdot\vec A_k(\vec r_p):
\label{eq:recip}
\end{equation}
as the current of ring $k$ in the flux of the probe's field through the ring, or as the probe's current element in the vector potential of ring $k$ at the probe.

The two readings correspond to the two ways of quantizing one partner with the other prescribed. With the probe's path prescribed, the Legendre transform in the angles $\theta_k$ gives the source Hamiltonian~\eqref{eq:Hk}. With the ring currents prescribed at their sharp values $\bar I_k$, the Legendre transform in the probe's coordinates gives $H_p=(\vec p-q_p\vec A_s)^2/2m$, with $\vec A_s=\sum_k\vec A_k$: the Hamiltonian of a charge in the solenoid's vector potential, on which the standard treatment rests. The two agree at first order in $q_p$. At second order they differ: Eq.~\eqref{eq:Hk} contains the source's diamagnetic response, $\propto\Lambda_k^2$, which $H_p$ omits, and $H_p$ contains $q_p^2A_s^2/2m$, which Eq.~\eqref{eq:Hk} omits. The Hamiltonian of the joint system contains both; it is not needed for the AB phase and will be treated in a separate work. Three consequences follow.

\subsection{Reciprocity}
\label{sec:reciprocity}
Equation~\eqref{eq:recip} holds exactly, at every instant, for any $\rho>a$ and for any planar path. For carriers in superpositions it holds for each eigenstate in the superposition, and hence for the mean currents. It is the symmetry of Neumann's formula: the energy of ring $k$'s current in the probe's potential equals that of the probe's current element in ring $k$'s potential. Integrated over the passage, with $\vec v_p\,dt=d\vec l$, it gives for each ring and any path
\begin{equation}
\frac{\bar I_k}{\hbar}\int_0^T\Lambda_k\,dt=\frac{q_p}{\hbar}\int_{\text{path}}\vec A_k\cdot d\vec l :
\label{eq:recipphase}
\end{equation}
the first-order phase of ring $k$ on the source side equals the phase of the probe in ring $k$'s vector potential. Summed over rings, the right-hand side becomes the probe's phase in the vector potential of the whole solenoid, $\vec A_s=\sum_k\vec A_k$. Its azimuthal component follows from Eq.~\eqref{eq:Akcomp} and the same integral~\eqref{eq:Fint} that made the summed one-form closed in Sec.~\ref{sec:sum}:
\begin{equation}
A_{s,\varphi}(\rho)=\frac{\mu_0\nu\bar I}{4\pi}\int F\,dz=
\begin{cases}\Phi/2\pi\rho, & \rho>a,\\ B_s\rho/2, & \rho<a,\end{cases}
\label{eq:As}
\end{equation}
the textbook potential of an infinite solenoid in the Coulomb gauge, with $B_s=\mu_0\nu\bar I$. The single identity~\eqref{eq:Fint} is thus read twice. On the source side it makes the sum of the rings' one-forms equal to $2\pi\nu a^2d\varphi$, Eq.~\eqref{eq:sumform}; on the probe side, multiplied by $\mu_0\nu\bar I/4\pi$, it is the solenoid's vector potential $\Phi/2\pi\rho$ at the probe. Consequently, for any planar path and term by term,
\begin{equation}
\sum_k\frac{\bar I_k}{\hbar}\int_0^T\Lambda_k\,dt=\frac{q_p}{\hbar}\int_{\text{path}}\vec A_s\cdot d\vec l .
\label{eq:recipsum}
\end{equation}

Three remarks follow. First, the source-side form shows what the probe-side form hides: each term is an ordinary, path-dependent two-body phase, and topology arises only from the cancellation of the rings' outside fields. Second, what the AB setting confines to the solenoid is the magnetic field, not the vector potential. By Stokes' theorem $\oint\vec A_s\cdot d\vec l=\Phi$ around every loop that encloses the solenoid, so $\vec A_s$ cannot vanish everywhere outside, except in singular gauges that move the flux onto a cut. What the cancellation of the rings' fields achieves is that $\vec A_s$ is curl-free outside, and it is this that makes the phase depend only on the winding. Third, Eq.~\eqref{eq:recipsum} holds for arbitrary planar paths, not only circles. Coulomb-gauge treatments of a quantized source have been described as limited to circular trajectories around a cylindrical solenoid~\cite{Saldanha2021}; for this source no such restriction arises.

\subsection{The probe's velocity}
\label{sec:velocity}
In the standard treatment the solenoid does not change the probe's velocity. With $H_p=\hat{\vec\pi}^{\,2}/2m$ and the kinetic momentum $\hat{\vec\pi}=m\hat{\vec v}=\hat{\vec p}-q_p\vec A_s$, the components of $\hat{\vec\pi}$ do not commute where there is a field. From $[\hat p_i,A_j]=-i\hbar\,\partial_iA_j$,
\begin{align}
[\hat\pi_x,\hat\pi_y]&=-q_p\big([\hat p_x,A_y]+[A_x,\hat p_y]\big)\notag\\
&=i\hbar q_p\big(\partial_xA_y-\partial_yA_x\big)=i\hbar q_pB_z ,
\label{eq:comm}
\end{align}
and in general $[\hat\pi_i,\hat\pi_j]=i\hbar q_p\epsilon_{ijl}B_l$. Heisenberg's equation then gives
\begin{equation}
m\frac{d\hat{\vec v}}{dt}=\frac{i}{\hbar}\big[H_p,\hat{\vec\pi}\,\big]=\frac{q_p}{2}\big(\hat{\vec v}\times\vec B-\vec B\times\hat{\vec v}\big),
\label{eq:Lorentzop}
\end{equation}
the Lorentz force in symmetrized form, with $\vec B=\nabla\times\vec A_s$. Outside the solenoid $\vec B=0$, so $\hat{\vec\pi}$ commutes with $H_p$ and the velocity is conserved. It is the kinetic momentum, not the canonical one, that commutes with $H_p$, and only because the field vanishes there. ACR turned this against local accounts of the phase: if the phase came from local interactions with the source, it would come with a transient change of the probe's velocity, which quantum mechanics excludes, and such an account leaves open why the velocity stays constant~\cite{ACR2015Comment,ACR2016}.

Ring by ring, the probe feels a force. By reciprocity, Eq.~\eqref{eq:recip}, the interaction with ring $k$ is that of the probe with $\vec A_k$, so for ring $k$ alone the field in Eqs.~\eqref{eq:comm} and~\eqref{eq:Lorentzop} is ring $k$'s own field at the probe. For a purely azimuthal potential, $\vec A=A_\varphi(\rho,z)\hat\varphi$, the curl in cylindrical coordinates has two components, $B_\rho=-\partial_zA_\varphi$ and $B_z=\rho^{-1}\partial_\rho(\rho A_\varphi)$. With $A_{k,\varphi}$ from Eq.~\eqref{eq:Akcomp}, which depends on the height $z_k$ of the ring above the probe's plane, the field of ring $k$ in the probe's plane is
\begin{gather}
B_{k,z}=\frac{\mu_0\bar I_k}{4\pi}\,\frac1\rho\,\partial_\rho\big[\rho F(\rho,z_k)\big],\notag\\
B_{k,\rho}=\frac{\mu_0\bar I_k}{4\pi}\,\partial_{z_k}F(\rho,z_k).
\label{eq:Bk}
\end{gather}
These do not vanish. In the far field, for the ring in the probe's plane ($z_k=0$), $\rho F\simeq\pi a^2/\rho$ (Sec.~\ref{sec:onering}), so that
\begin{equation}
B_{k,z}\simeq-\frac{\mu_0\bar I_k\,\pi a^2}{4\pi\rho^3},\qquad
[\hat\pi_x,\hat\pi_y]\simeq-i\hbar q_p\,\frac{\mu_0\bar I_ka^2}{4\rho^3},
\label{eq:Bkfar}
\end{equation}
the field of a magnetic dipole of moment $\bar I_k\pi a^2$ in its equatorial plane. For rings above or below the plane $B_{k,\rho}$ does not vanish either; it is odd in $z_k$ and pushes the probe out of its plane. For ring $k$ alone, therefore, the components of the probe's velocity do not commute, and by Eq.~\eqref{eq:Lorentzop} the probe is deflected.

The deflection is tied to the dependence of the ring's phase on the path (Sec.~\ref{sec:onering}). Deform the path by $\delta\vec r(t)$, with fixed endpoints. The phase $(q_p/\hbar)\int\vec A_k\cdot d\vec l$ changes by $q_p/\hbar$ times
\begin{align}
\delta\!\int\!\vec A_k\cdot d\vec l&=\int\big[(\delta\vec r\cdot\nabla)\vec A_k\cdot d\vec l+\vec A_k\cdot d(\delta\vec r\,)\big]\notag\\
&=\int\delta r_j\,dl_i\,\big(\partial_jA_{k,i}-\partial_iA_{k,j}\big)\notag\\
&=\int\vec B_k\cdot\big(\delta\vec r\times d\vec l\,\big),
\label{eq:sweep}
\end{align}
where the second line follows from integrating the second term by parts, the endpoints being fixed, and the third from $\partial_jA_i-\partial_iA_j=\epsilon_{jil}B_l$. The change of the ring's phase is the flux of $\vec B_k$ swept by the path. With $d\vec l=\vec v\,dt$ and $\vec B_k\cdot(\delta\vec r\times\vec v)=\delta\vec r\cdot(\vec v\times\vec B_k)$, the action $S_p^0+q_p\int\vec A_k\cdot d\vec l$ changes by $\int\big[-m\,d\vec v/dt+q_p\vec v\times\vec B_k\big]\cdot\delta\vec r\,dt$, so that requiring it to be stationary gives $m\,d\vec v/dt=q_p\vec v\times\vec B_k$: the Lorentz force of ring $k$. A path-dependent phase and a force on the probe go together, and both vanish only where $\vec B_k$ does.

Summing over rings with Eq.~\eqref{eq:Fint}, under conditions c4 and c5,
\begin{gather}
\sum_kB_{k,z}=\frac{\mu_0\nu\bar I}{4\pi}\,\frac1\rho\,\partial_\rho\Big[\rho\int F\,dz\Big]=
\begin{cases}0, & \rho>a,\\ \mu_0\nu\bar I, & \rho<a,\end{cases}\notag\\
\sum_kB_{k,\rho}=\frac{\mu_0\nu\bar I}{4\pi}\int\partial_zF\,dz=0 .
\label{eq:Bsum}
\end{gather}
Outside the solenoid the forces of the rings cancel, the components of the probe's velocity commute, and $[H_p,\hat{\vec v}\,]=0$: the velocity is conserved. The cancellation is the one that makes the phase topological. By Eq.~\eqref{eq:Bk}, the curvature of ring $k$'s one-form is
\begin{equation}
d\omega_k=\partial_\rho(\rho F)\,d\rho\wedge d\varphi=\frac{4\pi}{\mu_0\bar I_k}\,\rho\,B_{k,z}\,d\rho\wedge d\varphi ,
\label{eq:curvB}
\end{equation}
so that for uniform currents the summed curvature $\sum_kd\omega_k$ is proportional to $\rho\sum_kB_{k,z}$ and vanishes with it, by Eq.~\eqref{eq:Bsum}. This is why the summed one-form is $2\pi\nu a^2d\varphi$ outside, Eq.~\eqref{eq:sumform}, with $d(d\varphi)=0$. Conservation of the probe's velocity and topology of the phase are thus one statement, Eq.~\eqref{eq:Bsum}: the curvatures of the rings, which are their fields at the probe, cancel outside the solenoid. For carriers in superpositions it holds for the mean currents, as topology does (Sec.~\ref{sec:sum}).

This answers, within the model, the question raised in Refs.~\cite{ACR2015Comment,ACR2016}. The phase does arise from local two-body interactions, and each of them, alone, would change the probe's velocity; their sum does not. In the source-side reading the probe rotates every carrier, which is Vaidman's displacement (Sec.~\ref{sec:product}); the reactions of the rings on the probe are the Lorentz forces of the fields~\eqref{eq:Bk}, and they cancel ring against ring. A local origin of the phase and the constant velocity required by quantum mechanics are therefore compatible. They rest on the same conditions and fail together: for a finite or non-uniform stack a leakage field outside both deflects the probe and makes its phase depend on the path. At second order in $q_p$ the source's responses, the Lenz force of the induced currents and the electrostatic polarization of the source, exert forces of their own; they are even in $q_p$, independent of $\Phi$ and present at zero flux, so they are not part of the AB effect. The absence of a flux-dependent force agrees with the absence of a flux-dependent time delay observed by Caprez, Barwick and Batelaan~\cite{Caprez2007}.

\subsection{Counting once}
\label{sec:once}
The joint Lagrangian~\eqref{eq:Ljoint} contains the probe--source interaction once. We now show that the interference pattern contains it once as well.

Consider again the interferometer of Sec.~\ref{sec:sum}, in which the probe is treated semiclassically and its wave function on branch $b$, $\psi_b=\mathcal A_b\,e^{iS_p^0[b]/\hbar}$, carries only its free action. By Eq.~\eqref{eq:P}, the source enters the interference only through the overlap $\langle S_R|S_L\rangle$, which is the Feynman--Vernon influence functional of this system~\cite{FeynmanVernon1963}: the whole effect of the source on the probe's interference once the source is traced out. For eigenstates, $|S_0\rangle=|\{n_k\}\rangle$, it is a phase, by Eqs.~\eqref{eq:overlapprod} and~\eqref{eq:ringoverlap} with $p_k(n)=\delta_{n,n_k}$,
\begin{equation}
\langle S_R|S_L\rangle=\exp\Big[i\sum_k\big(\gamma_{n_k}^{(L)}-\gamma_{n_k}^{(R)}\big)\Big].
\label{eq:Sphase}
\end{equation}
The free phases in Eq.~\eqref{eq:gamman} are the same on both branches and cancel, and the diamagnetic phases are of second order. By Eq.~\eqref{eq:recipsum} the first-order part is
\begin{equation}
\sum_k\frac{\bar I_k}{\hbar}\Big[\int_0^T\Lambda_k^{(L)}dt-\int_0^T\Lambda_k^{(R)}dt\Big]=\frac{q_p}{\hbar}\oint\vec A_s\cdot d\vec l=\frac{q_pw\Phi}{\hbar},
\label{eq:overlapAB}
\end{equation}
where the loop is $C$, $L$ followed by $R$ reversed (Sec.~\ref{sec:onering}), and $w$ is its winding number. Substituted in Eq.~\eqref{eq:P}, this makes the interference term $2\,\mathrm{Re}\,e^{i(S_{\text{eff}}[L]-S_{\text{eff}}[R])/\hbar}$, up to second-order terms and normalization, with
\begin{equation}
S_{\text{eff}}[b]=S_p^0[b]+q_p\int_b\vec A_s\cdot d\vec l .
\label{eq:Seff}
\end{equation}
This is the standard minimal coupling, and it appears exactly once: the probe's own action $S_p^0$ contains no vector potential, and the term $q_p\int\vec A_s\cdot d\vec l$ comes entirely from the source's overlap. The source-side phase of Secs.~\ref{sec:onering} and~\ref{sec:sum} and the probe-side phase $(q_p/\hbar)\int\vec A_s\cdot d\vec l$ are the same term evaluated in two ways, not two contributions to be added.

The double count is now easy to see. If the probe were also given the coupling to the source's vector potential, $\psi_b\propto e^{iS_{\text{eff}}[b]/\hbar}$, while the source evolved in the probe's flux as in Eq.~\eqref{eq:Sb}, the interference term would carry $e^{i(S_{\text{eff}}[L]-S_{\text{eff}}[R])/\hbar}\langle S_R|S_L\rangle$, and the AB phase would appear twice, $2q_pw\Phi/\hbar$. This is the double counting found by Pearle and Rizzi, who obtained twice the AB shift when both the probe and the source were quantized and removed the excess variationally~\cite{PearleRizzi2017b}. Here it does not arise, because the single interaction term of Eq.~\eqref{eq:Ljoint} is used once, either in the source's evolution or in the probe's action, but not in both. It also bears on the proposal to split the phase into equal source and probe halves~\cite{Gao2026Half}: there is one interaction term, and dividing it in two is a matter of labeling.

%======================================================================
\section{Phase equals angular momentum times rotation}
\label{sec:product}

\subsection{The rotation of the carriers}
Section~\ref{sec:hamiltonian} showed that, at first order, the probe rotates every carrier by $-\beta_k$. Classically the same follows from $I_{\text{eff}}\dot\theta_k=p_k-q_c\Lambda_k/2\pi$: the probe changes the carrier's angle by $\Delta\theta_k=-\beta_k$, with $\beta_k$ the line integral of Eq.~\eqref{eq:beta}, the same for every carrier on the ring, whatever its angular momentum. Like the single-ring phase it is a line integral over the probe's path: independent of the probe's speed, dependent on the path's shape. Classically the carrier is accelerated by the electromotive force while the probe approaches and decelerated while it recedes; no net angular momentum is transferred ($\int\dot\Lambda_k\,dt=0$), but a permanent rotation remains ($\int\Lambda_k\,dt\neq0$). In the far field, for the ring in the probe's plane and a circular arc, $\beta_k\simeq q_c\mu_0q_pa^2\Delta\varphi/(8\pi I_{\text{eff}}\rho)$.

Quantum mechanically, the passage acts on ring $k$ as a rotation operator times a phase that does not depend on the state,
\begin{equation}
U_k^{\text{probe}}=e^{i\hat p_k\beta_k/\hbar}\,e^{i\gamma_{k,\text{dia}}},\qquad e^{i\hat p_k\beta_k/\hbar}|n\rangle=e^{in\beta_k}|n\rangle ,
\label{eq:rotop}
\end{equation}
which is the factorized evolution of Sec.~\ref{sec:hamiltonian}: the probe-dependent phase of eigenstate $n$ is linear in $n$. As in Sec.~\ref{sec:sum}, Eq.~\eqref{eq:rotsplit}, the rotation splits into a phase, set by the mean angular momentum, and a rotation about the mean, generated by the deviation $\hat p_k-\langle\hat p_k\rangle$. On an eigenstate the second factor is the identity, and the whole rotation is a phase. On a packet it displaces the carrier and carries no first-order phase, since its generator has zero mean.

\subsection{The product formula}
\label{sec:productformula}
The first-order phase that ring $k$ contributes on a branch, Eq.~\eqref{eq:Sb}, is therefore, for any state of the carrier,
\begin{equation}
\gamma_k^{(1)}=\frac{\langle\hat I_k\rangle}{\hbar}\int\Lambda_k\,dt=\langle n\rangle_k\beta_k=-\frac{\langle\hat p_k\rangle\,\Delta\theta_k}{\hbar} ,
\label{eq:product}
\end{equation}
the product of two factors of different origin: the carrier's mean canonical angular momentum $\langle\hat p_k\rangle$, unchanged by the probe and what produces the flux, which for an eigenstate is sharp, so that $\gamma_k^{(1)}=n_k\beta_k$; and the rotation $\Delta\theta_k$, which is the source's response to the probe, of order $q_p$ and independent of $\Phi$ and of the carrier's state. Equivalently, the phase is (source current) $\times$ (time-integrated probe flux), the bilinear form of a magnetic interaction. Equation~\eqref{eq:product} is Vaidman's ``momentum times displacement''~\cite{Vaidman2012}, derived here carrier by carrier from the exact dynamics.

The two interpretations of the effect correspond to the two factors of Eq.~\eqref{eq:rotsplit}. ACR emphasize that a sharp, unchanged source quantity is required~\cite{ACR2016} and that the phase arises without a corresponding local effect~\cite{ACR2015Comment,ACR2016}. In the present model what is required is not sharpness but the mean: the phase factor $e^{i\langle\hat p_k\rangle\beta_k/\hbar}$ carries the whole first-order phase. Sharpness is what makes the second factor trivial, so that the rotation leaves no trace and the phase appears at full visibility; this is the situation of carriers in angular-momentum eigenstates (Sec.~\ref{sec:sum}), for which the rotation acts on a uniform density. Vaidman emphasizes the source's displacement~\cite{Vaidman2012}. That displacement is the second factor, the rotation about the mean, and it carries the record, not the phase. The phase needs the rotation angle $\beta_k$ and the mean angular momentum together; it does not need the displacement to be visible.

\subsection{Zero flux}
\label{sec:zeroflux}
The product formula~\eqref{eq:product} separates what the probe does to the source, the rotation $\beta_k$ of every carrier, from what the source brings to the phase, the carriers' mean angular momenta. A source without flux makes this separation concrete. Its rings respond to the probe exactly as before, so every effect of the interaction that does not involve the carriers' angular momenta survives, while the phase, which does, may not. Comparing the two sources shows which effects of the interaction come with the flux and which do not, and completes the analysis of Sec.~\ref{sec:productformula}.

Consider then a source that interacts with the probe exactly as before but whose mean currents vanish, so that $\langle\Phi\rangle=0$: (a) every carrier in $n_k=0$; (b) the carriers localized in angle, with distributions $p_k(n)$ symmetric about $n=0$, so that $\langle n\rangle_k=0$; or (c) the rings split into two sets in states $\pm n$, interleaved along the axis so that every length of order $\rho$ contains equally many of each; the outside field is then exponentially small, as for discreteness in Sec.~\ref{sec:sum}, while an arrangement that separates the two sets leaves a field outside (Sec.~\ref{sec:conditions}).

\begin{table*}[t]
\caption{What the probe does to the source with and without flux. Every entry is computed from the same Hamiltonian~\eqref{eq:Hk}; only the carriers' angular momenta differ.}
\label{tab:zeroflux}
\begin{ruledtabular}
\begin{tabular}{p{4.4cm}p{5.0cm}p{3.0cm}p{3.0cm}}
Quantity & Expression & With flux & Zero flux \\
\hline
Probe flux through ring $k$ & $\Lambda_k=\frac{\mu_0q_p}{4\pi}v_\varphi F(\rho,z_k)$ & present & unchanged \\
Transient induced current & $\delta I_k=-q_c^2\Lambda_k/4\pi^2I_{\text{eff}}$ & present & unchanged \\
Rotation of every carrier & $\Delta\theta_k=-\beta_k$, Eq.~\eqref{eq:beta} & present & unchanged \\
Diamagnetic phase & $-\frac{q_c^2}{8\pi^2I_{\text{eff}}\hbar}\sum_k\int\Lambda_k^2dt$ & present & unchanged \\
Visibility (localized carriers) & $\prod_ke^{-\Delta\beta_k^2/8\sigma_{\theta,k}^2}$ & reduced & reduced equally \\
First-order (AB) phase & $\frac1\hbar\sum_k\langle\hat I_k\rangle\int\Lambda_k\,dt=q_p\langle\Phi\rangle w/\hbar$ & present & vanishes \\
\end{tabular}
\end{ruledtabular}
\end{table*}

None of the following involves $n_k$, and all are unchanged at zero flux (Table~\ref{tab:zeroflux}): the probe's flux through each ring and its electromotive force; the transient current change, the same for every carrier; the rotation $\beta_k$; the diamagnetic phase; and, for localized carriers, the loss of visibility (Sec.~\ref{sec:sum}). Since $\beta_k$ does not depend on $n$, a source of localized carriers without flux reduces the visibility exactly as one with flux: decoherence without an AB phase. Only two things vanish: the mean flux $\langle\Phi\rangle$ and the first-order phase. ACR's examples give a phase without a corresponding local effect; the zero-flux source gives an effect without a phase. Together they locate the AB phase in neither the source's angular momentum nor its displacement alone, but in the product of its mean angular momentum and its rotation.

The diamagnetic phase, the last term of Eq.~\eqref{eq:gamman} summed over rings, is second order in $q_p$, independent of the source's state, and depends on the probe's speed through $\int v_\varphi^2dt$; it is a dynamical phase, not a geometric one. By reciprocity it is the phase of the probe's interaction with the currents it induces in the solenoid, a magnetic image phase. In the far field ($\rho\gg a$) and for a magnetic inertia, for which the carrier's angular momentum is $q_c/2\pi$ times the solenoid's flux $\mu_0\nu\pi a^2I$, so that $\nu q_c^2/I_{\text{eff}}\simeq4\pi/\mu_0a^2$,
\begin{equation}
\gamma_{\text{dia}}\simeq-\frac{3\mu_0q_p^2a^2}{256\,\hbar}\int_0^T\frac{v_\varphi^2}{\rho^3}\,dt ,
\label{eq:dia}
\end{equation}
which for a half circle at speed $v$ is $|\gamma_{\text{dia}}|\simeq(3\pi/256)(\mu_0q_p^2v/\hbar)(a/\rho)^2\simeq1.1\times10^{-4}(a/\rho)^2$ rad for an electron at $10^7$ m/s. It is even in the probe's field and cancels between mirror-symmetric branches.

It is worth noting that a zero-flux source can also be built from Vaidman's model of the solenoid, two coaxial cylinders with opposite charges rotating in opposite directions~\cite{Vaidman2012}. Each cylinder is a stack of rings of its own radius, so the results above apply to each separately, and by Eq.~\eqref{eq:AB} each contributes $q_p\Phi_iw/\hbar$. With \emph{equal} charges rotating in opposite directions and $\Phi_1=-\Phi_2$, the phases cancel although the probe's electromotive force pushes both cylinders the same way: the rotations have the same sign while the momenta are opposite. With Vaidman's opposite charges the rotations are opposite as well, the fluxes add, and so do the phases.

In terms of Eq.~\eqref{eq:rotsplit}, the sources of this section and those of ACR are opposite limits. For eigenstates with flux, the rotation about the mean is trivial and the phase factor is not: a phase without a trace. For localized carriers without flux, $\langle\hat p_k\rangle=0$, so the phase factor is one, while the rotation about the mean is the same as with flux: a trace without a phase. A source of localized carriers with flux has both, the AB phase of its mean flux and the same loss of visibility. The probe does the same thing in every case: it rotates every carrier by $\beta_k$. What the source shows of that rotation is set by its angular momentum, by the mean as a phase and by the spread as a record.

\subsection{Open paths}
\label{sec:open}
At an intermediate time $t$ the first-order phase accumulated on branch $b$ is, by the same sum over rings, $\gamma^{(b)}(t)=(q_p\langle\Phi\rangle/2\pi\hbar)[\varphi^{(b)}(t)-\varphi(0)]$. This value depends on a convention: the total derivative $q_c\,d\chi_k/dt$ removed in Eq.~\eqref{eq:Lpk} vanishes over the full passage but leaves a boundary term at intermediate times, and on the probe side the value corresponds to the Coulomb gauge. In another gauge it differs by a term that depends only on the probe's position. The intermediate phase is therefore not observable by itself, in agreement with Refs.~\cite{Hayashi2023,Saldanha2024,Wakamatsu2024}; recombining the branches at time $t$ defines a new closed loop, and the phase measured is again topological.

What is gauge invariant at every intermediate time lies on the source side: the current change of each ring, $\delta I_k(t)=-q_c^2\Lambda_k(t)/4\pi^2I_{\text{eff}}$, which vanishes after the passage, and the partial rotation $\beta_k(t)$, which builds up during the passage and remains. Both are determined by $\Lambda_k$, the flux of the probe's field through the ring. The gauge-invariant record of an open probe path is thus the rotation of the source, not a phase of the probe.

%======================================================================
\section{Discussion and conclusions}
\label{sec:conclusions}

We have treated the solenoid of the AB effect as an exactly solvable quantum system: independent carriers on coaxial rings, coupled to the probe at Darwin order through the flux of the probe's magnetic field through each ring. The source Hamiltonian depends only on the carriers' angular momenta, so the evolution is exact for any state of the source, and its first-order effect is a rotation of every carrier by an angle that does not depend on the carrier's state. Within this model the four questions of the Introduction have definite answers.

The first question is how local interactions add up to a topological phase. Each ring contributes a phase that is a line integral over the probe's path. It does not depend on the probe's speed, but it depends on the shape of the path: for a closed loop it is the flux of the ring's own magnetic field through the loop, which is gauge invariant and geometric. Topology is a collective property of the source. It appears only in the sum over rings, because the rings' fields cancel outside a long solenoid with uniform mean currents. By reciprocity, the phase of each ring equals, at every instant and for any planar path, the phase of the probe in that ring's vector potential, so that the sum over rings is the standard coupling of the probe to the solenoid's vector potential.

The second question is why the probe's velocity stays constant. Each ring alone exerts a Lorentz force on the probe: the components of the probe's velocity do not commute, the probe is deflected, and its phase depends on the path. These are one fact, the ring's field at the probe, which is also the curvature of the ring's phase. The cancellation that makes the sum topological also removes the forces, so that outside a long, uniform solenoid the probe's velocity is conserved. The phase arises from local interactions, each of which alone would change the probe's velocity, while their sum does not; this answers the question raised by ACR.

The third question is whether the interaction is counted once. With the probe's kinetic term added, the probe--source interaction is a single term of the Lagrangian, bilinear in the probe's velocity and the ring currents. Quantizing the source with the probe's path prescribed gives the source Hamiltonian; quantizing the probe with the currents prescribed gives the Hamiltonian of a charge in the solenoid's vector potential. The source-side and probe-side phases are two readings of this one term, and tracing out the source gives the probe the standard minimal coupling exactly once.

The fourth question is whether the phase comes from the source's angular momentum or from its displacement. The first-order phase of each ring is the product of the carrier's mean canonical angular momentum and the rotation that the probe imparts to it, and both are needed. Splitting the rotation into a phase set by the mean and a rotation about the mean separates two effects. The mean gives the AB phase of the mean flux, for eigenstates and superpositions alike. The spread about the mean turns the rotation into a record of the probe's path, which reduces the visibility. Sharp angular momentum, which ACR require, is what makes this record vanish, not what produces the phase; Vaidman's displacement is the record, while the phase needs the rotation angle and the mean angular momentum together. A source with zero mean flux shows the separation directly: the rotation, the induced currents, the diamagnetic phase and, for localized carriers, the loss of visibility all persist, and only the AB phase vanishes.

The two properties that make the AB effect ideal, a topological phase and full visibility, therefore have different origins. Topology comes from the cancellation of the rings' outside fields in a signed sum, and requires uniform mean currents. Full visibility comes from the division of the source into many weakly coupled carriers, whose contributions to the loss enter as squares and fall as $1/\nu$; a macroscopic solenoid records nothing of the probe's path.

The model has limitations. The electrostatic coupling between the probe and the carriers is neglected (condition c6), and the angle-dependent carrier--carrier interactions that would screen it are neglected too (condition c3); in a real solenoid electrostatic shielding plays this role. The carriers are independent and rigidly confined, and the inertia matrix is replaced by a single effective moment of inertia, which is exact for the AB term and accurate in the far field for the second-order terms. Within these limits the results are exact.

The same Lagrangian, with the probe as a dynamical degree of freedom, describes the interferometer, the bound state and scattering. A source-based treatment of all three, including the electrostatic coupling, the scattering of the probe from a penetrable source of finite radius, and the classical limit, will be given separately.

Finally, this work does not attempt to settle whether the AB effect is local or nonlocal. That debate turns on questions beyond the model: what locality should mean for phases and for gauge-dependent quantities, the role of the quantized electromagnetic field, and arguments, such as those based on modular variables~\cite{ACR2016}, that a source described at Darwin order does not address. What the model provides is exact answers, within its assumptions, to specific questions raised in that debate: how local two-body interactions add up to a topological phase, why the particle's velocity stays constant, whether the interaction is counted once, and what the source's angular momentum and its displacement each contribute.

\section*{Data Availability}
No data were created or analyzed in this study.

\section*{Conflicts of Interest}
The author declares no conflict of interest.

\section*{AI Use Disclosure}
The author used Claude (Anthropic; Claude Opus models, including Opus 5.5 and Opus 5.6, accessed through claude.ai, November--December 2026) as an assistant throughout this work, directed by the author through iterative prompts. It was used for brainstorming on the physical questions and on possible approaches to them, to check and extend derivations, to carry out symbolic and numerical checks, to search the literature and check the references, to write the code that draws Fig.~\ref{fig:geometry} from the author's specification (see its caption), and to draft text. The author formulated the problem and the model; the organization of the paper, its flow and the sequence of its arguments followed the author's direction; and the author edited and scrutinized the text substantially through many rounds of revision. The author checked the derivations and equations independently and the descriptions of the cited works against the papers, and takes full responsibility for the content of this paper.

\end{document}